# Shelter choice behavior during travel under sustained threat

**Andrii Galkin**, Ph.D., DSc
Professor, Transport systems and logistics
O. M. Beketov National University of Urban Economy in Kharkiv
17 Chornoglazivska Street, Kharkiv 61001, Ukraine
Andriy.Galkin@kname.edu.ua

Global MIT At-Risk Fellow
Massachusetts Institute of Technology
77 Massachusetts Avenue, Cambridge, MA 02139, USA
agalkin@mit.edu

**Kaili Wang***, Ph.D.
Postdoc Fellow, Department of Civil & Environmental Engineering
Massachusetts Institute of Technology
77 Massachusetts Avenue, Cambridge, MA 02139, USA
kaili668@mit.edu

**Moshe Ben-Akiva**, Ph.D.
Edmund K. Turner Professor, Department of Civil & Environmental Engineering
Massachusetts Institute of Technology
77 Massachusetts Avenue, Cambridge, MA 02139, USA
Email: mba@mit.edu

*Corresponding Author

# ABSTRACT

This study introduces in-motion protection as a mobility-sensitive framework for examining whether travelers seek shelter or continue their trips across varying travel and threat contexts and introduces interruptibility as a transport-policy concept. The analysis uses a stated-preference choice experiment conducted in Kharkiv, Ukraine, with 401 valid respondents. An Independent Availability Logit model with a latent variable (IAL-LV) is developed to jointly represent probabilistic choice-set formation, in which a common continuous attitudinal construct enters the alternative-specific availability function. Conceptually, the study extends civil protection planning beyond fixed-site sheltering to in-motion protection during ongoing trips. This perspective recognizes that exposure to a threat while individuals are already traveling requires them to consider whether to interrupt, redirect, or continue their trips under pressure. The results reveal substantial differences in perceived availability across shelter types. Dual-use facilities exhibit the highest availability probability. The Accessibility–Safety latent variable has heterogeneous effects on choice-set formation, increasing the availability propensities of dual-use facilities and continuing trips while reducing those of simple shelters and shelter stops. Access pressure, defined as the ratio of time required to reach a shelter to the remaining warning time, has a statistically significant negative effect on shelter utility. The findings can help civil protection and transport agencies strengthen the resilience of transport systems in conflict-affected areas by prioritizing time-feasible shelter access, integrating well-connected dual-use facilities into transport networks, and establishing mode-specific procedures that allow travelers to interrupt or redirect ongoing trips safely.

# 1. Introduction

Civil protection systems have traditionally approached sheltering as a fixed-site problem (Khalili et al. 2024). The implicit assumption is that protective action begins from home, workplace, school, hospital, or other stationary location, from which individuals either remain in place or move toward a designated refuge (Jin et al. 2021; Yu et al. 2026). Urban transport has generally remained outside this core paradigm, treated as a transient setting and ecluded the protection system. Under sustained threat, however, this distinction becomes increasingly untenable. When alerts recur during everyday urban life, many protective decisions are made not from fixed origins but from trips already underway. In such conditions, the relevant transport-policy question extends from where shelters are located to whether travelers already in motion can realistically interrupt their trips and convert mobility into protection.

This problem is especially important under protracted threat, where mobility is reorganized around recurrent disruption. In Ukraine, wartime normalization emerged as the initial emergency phase gave way to a more durable expectation of functioning under threat. Following the failure of Russia’s initial rapid-offensive strategy and the partial reduction in attack intensity outside the most exposed areas, economic activity increasingly resumed where conditions permitted (Radio Svoboda 2022). The resulting situation was not a return to peacetime normality, but a hybrid wartime order in which routine life coexisted with repeated alerts, insecurity, and continual protective adaptation. Under such conditions, continuous sheltering is socially and economically infeasible, and protective behavior shifts from universal interruption toward situational decisions about whether, when, and where to suspend ongoing activities and travel. Research on wartime urban mobility in Ukraine shows that everyday movement persists after the initial shock and adapts to repeated alerts, damaged infrastructure, and changing operating conditions (Galkin 2025; Rossolov et al. 2025; Olkhova et al. 2025). Transport systems are therefore expected to preserve a degree of continuity while also enabling protective action. This creates a practical challenge: cities continue to sustain mobility under threat, while shelter standards still tend to assume that protective action begins from fixed locations, which leaves the transport system outside the protective chain.

This paper addresses this challenge through the concept of in-motion protection. From this perspective, the key behavioral mechanism is interruptibility, defined as the extent to which travelers can feasibly suspend or redirect an ongoing trip and reach a credible protective shelter within the time available before an anticipated threat. Interruptibility depends on travelers’ willingness to seek protection, as well as on threat types, current travel mode, trip purpose, remaining time budget, access to shelter alternatives and attributes of potential shelters.

This study applies the Independent Availability Logit model with a latent variable (IAL-LV) to model this behavioral process. The model jointly represents probabilistic choice-set formation and random utility maximization (RUM) based choice behavior, allowing the latent variable to influence whether a particular shelter type is perceived as available in individuals’ choice set. The empirical analysis is based on a stated-preference (SP) choice experiment conducted in Kharkiv, Ukraine, between August and October 2025. Kharkiv is located around 20 km from the Russian border which makes in-motion travel interruption a routine decision for its travelers. The final sample contains 401 valid respondents and includes socioeconomic characteristics, attitudinal importance of shelter attributes, and SP shelter choices.

The study makes three contributions. First, conceptually, it shifts the analytical focus of shelter policy from fixed origins to travelers already in motion. Second, methodologically, the study integrates the Independent Availability Logit (IAL) and latent-variable (LV) frameworks by allowing a common continuous attitudinal construct to enter the alternative-specific probabilistic choice-set formation equations. Unlike conventional IAL applications based only on observed characteristics or independently distributed random constraints, the proposed specification uses psychometric indicators to represent correlated attitudinal heterogeneity in the consideration of alternatives. Third, empirically, it provides evidence from Kharkiv on how access pressure, shelter profiles, and travel and alert context shape the decision to interrupt or continue ongoing trips. Together, these contributions position shelter choice as a transport-planning problem and provide evidence for joint action by civil-defence and transport authorities on time-feasible shelter access, threat-specific warnings and transit interruption procedures, supporting resilient everyday mobility in cities under recurrent threat.

The remainder of the paper proceeds as follows. Section 2 develops the conceptual framework and positions the study within the literature on transport resilience, accessibility, and protective action. Section 3 presents the survey and experimental design. Section 4 presents the modeling methodology, and Section 5 reports the descriptive statistics and model estimation results. Section 6 discusses the findings and their policy implications, and Section 7 concludes the paper.

## 2. Literature review

This study lies at the intersection of three research areas: shelter planning, transport resilience, and protective-action behavior. Each provides part of the conceptual foundation for understanding sheltering during travel, but none fully explains how travelers already in motion decide whether to interrupt an ongoing trip seeking protection or continue traveling. The literature review therefore focuses on the gap between fixed-site sheltering assumptions and the mobility conditions under which protective decisions are made during recurrent threats.

### 2.1 From fixed-site sheltering to in-motion protection

Conventional shelter planning is predominantly organized around fixed origins. Protective action is typically assumed to begin from home, workplace, school, hospital, open space, or other stationary location, with planning centered on shelter stock, capacity, classification, and spatial coverage from these sites (Yang et al. 2018; Yu et al. 2026; Xu et al. 2016; Bailey and Deshazo, 2008; Wei et al. 2020; Jin et al. 2021; Li et al. 2012). This perspective remains important, but it is incomplete under sustained threat because alerts frequently occur while people are already traveling. In such cases, the relevant question extends from whether a shelter exists nearby to whether a traveler can suspend an ongoing trip and reach a credible protective option within the available warning time.

In-motion protection differs from conventional en-route evacuation in three respects. First, the destination is a nearby shelter, not a remote safe zone. Second, the threat is recurrent rather than episodic, producing normalization rather than one-off flight. Third, the decision is embedded in routine activity schedules, making trip interruption a schedule cost beyond the pure travel cost. Evidence from Ukraine indicates that wartime mobility persists after the initial shock as everyday travel adapts to repeated alerts, damaged infrastructure, changing operating conditions, and persistent uncertainty (Galkin et al. 2025; Olkhova et al. 2025). Related studies similarly show that conflict reorganizes mobility patterns, modal practices, and movement constraints while travel continues (Waller et al. 2023; Shu et al. 2024; Borowska-Stefańska et al. 2025; Havlin, 2026). This creates a hybrid operating environment in which routine mobility continues but is repeatedly interrupted by risk. Transport environments therefore become locations from which protective action must begin, including stops, platforms, transfer facilities, sidewalks, and road corridors.

### 2.2 Transport resilience, shelter accessibility, and interruptibility

Transport resilience research provides an important starting point by examining how systems prepare for, absorb, adapt to, and recover from disruption (Mattsson and Jenelius, 2015; Gonçalves and Ribeiro, 2020; Gu et al. 2020). However, literature has generally emphasized network continuity, reliability, and recovery. Under sustained threat, continuity alone is insufficient because a system may continue operating while offering travelers few realistic opportunities to interrupt movement safely. The relevant resilience question therefore extends from whether the transport system continues to function to whether it preserves credible opportunities for protective interruption.

Accessibility research shifts attention from infrastructure presence to the opportunities that can be reached under real-world constraints (Lucas, 2012, 2019). Applied to protective behavior, this implies that nominal proximity to a shelter differs from usable access. . Protective accessibility depends on network-based travel time, the remaining warning window, the traveler’s current position, and the friction involved in leaving an ongoing trip. Recent work in conflict settings has begun to operationalize this perspective. The *Passafeguard* framework links transit stops to time-verified shelter reachability and identifies high-mobility, low-protection locations through GIS-based isochrone analysis (Galkin et al. 2025). The related 15-minute protection concept evaluates if protective facilities can be reached within defined time thresholds and monitors spatial disparities in protective accessibility (Galkin, 2025; Galkin 2026).

These approaches establish the spatial and temporal conditions under which protection may be reachable, but they stop short of modelling how travelers respond to those conditions. A shelter may be geographically close yet remains behaviorally irrelevant if reaching it consumes too much of the available warning time, if its entrance is unclear, or if the traveler is committed to a mode or route that is difficult to interrupt.

### 2.3 Protective action and shelter choice during travel

Protective-action research shows that warnings translate into action only under certain conditions. Individuals are more likely to respond when the threat is perceived as credible, the recommended action is understandable, and a feasible protective option is available (Sorensen et al. 2004; McBride et al. 2020). Most of this literature, however, implicitly assumes a person located at a relatively stable origin. A traveler already in motion faces additional constraints, including route commitment, incomplete local knowledge, uncertain shelter conditions, and the operational difficulty of stopping, alighting, or abandoning a trip.

Individuals already in motion do not make decisions from a neutral behavioral state; instead, they respond under route commitment, imperfect information, time pressure, uncertain shelter quality, and the practical costs of interrupting or abandoning a trip. The key issue, therefore, combines willingness to seek protection with the extent to which travel environment turns a warning into an actionable option. What is missing is a behavioral framework that treats sheltering during travel as a decision-making process. The first question is whether a protective option is feasible and attractive enough to enter travelers’ consideration. The second is how, conditional on being considered, individuals evaluate trade-offs among alternatives based on the characteristics of each shelter option.

More broadly, the behavioral modeling perspective is essential in this context because protective action under sustained threat depends on the physical availability of shelter and on how travelers perceive, evaluate, and respond to the constraints and attributes of the available options (Ben-Akiva and Boccara, 1995). This is also in line with recent Ukrainian evidence showing that mobility intentions under war are by service conditions together with psychological and socio-demographic factors that mediate perceived feasibility and willingness to travel under threat (Dadashzadeh et al. 2025).

### 2.4 Summary

Taken together, the reviewed literature shows that shelter choice during travel lies at the intersection of several research domains. Transport resilience research explains how systems absorb disruption, adapt, and maintain functionality, but it remains more focused on continuity and recovery than on travelers’ ability to interrupt movement safely under threat (Mattsson and Jenelius, 2015; Gonçalves and Ribeiro, 2020). Accessibility research establishes that meaningful access depends on opportunities that can actually be reached under prevailing prevailing constraints, with nominal proximity alone insufficient, , although only recent studies have extended this logic to short-warning protective access from transport environments (Lucas, 2012, 2019; Galkin et al. 2025). Protective-action research shows that warning response depends on the availability of feasible and credible protective options, yet it rarely treats travelers already in motion as its primary analytical subject (Sorensen et al. 2004; McBride et al. 2020). Finally, choice modeling provides the analytical tools needed to represent how travelers form consideration sets, evaluate shelter and trip continuation alternatives, and translate warnings into protective action. Collectively, these strands point to the need for a mobility-sensitive behavioral framework that links transport context, protective accessibility, choice-set formation, and shelter choice.

## 3. Survey & experimental design

### 3.1 Survey components

The questionnaire has three major sections. The first section captures sociodemographic attributes. Respondents were asked to report their personal and household information. The second section captures attitudes towards shelter attributes. This section asks respondents to evaluate attributes of shelter and protection that may influence the decision to interrupt. These attributes include factors such as travel time to shelter, safety, comfort, inclusivity, likely crowding or capacity, and general usability. The third section consists of stated-preference (SP) choice experiments. Respondents were presented with shelter choice situations in which shelter and trip-related attributes varied systematically.

## 3.2 Experimental design

The stated-preference (SP) experiment is designed to examine shelter choice when an alert is received during an ongoing urban trip. Each choice task presented respondents with five alternatives: four sheltering options and the option to continue the current trip. The definitions of each alternative are as follows:

- **Simple shelter** denotes a basic option offering minimal protective functionality. It represents a nearby, but relatively low protection shelter that may be usable in an emergency.
- **Civil protection structure** denotes a formally designated protective facility intended primarily for sheltering during attacks and therefore representing the most conventional shelter type.
- **Dual-use facility** denotes an everyday building or public facility that also functions as a shelter during alerts. This alternative captures spaces spaces designed for purposes beyond civil protection, which may offer higher usability, better amenities, or higher accessibility conditions.
- **Shelter stop** denotes a transport-linked shelter option, such as a protected stop, station-adjacent shelter. This alternative represents protection that can be accessed directly from an ongoing trip.
- **Continuing trip** represents the decision not to interrupt and instead remain in motion despite the threat.

The SP scenarios are designed as a blocked constrained reference-profile design (Palhazi Cuervo et al. 2016). Attributes are varied around field-based reference profiles following partial-profile logic and threat types are deliberately coupled with time budget to preserve real-world plausibility. The design varies both the travel context and the attributes of the available sheltering alternatives. Contextual attributes describe the situation in which the alert is received, including travel mode, trip purpose, threat type, time budget, and expected time in shelter. The contextual design is organized around five sub contexts, which are repeated across the three travel-mode blocks. As a result, each respondent faced 15 SP scenarios in total.

**Table 1** summarizes contextual attributes for the SP scenarios as well as five sub contexts are denoted as C1 to C5. Contexts C1 to C3 represent typical combinations of threat type, time budget, and expected time in shelter based on conditions experienced by (one of) the authors in Kharkiv. UAV threats are paired with longer decision windows, whereas ballistic and missile threats are represented with shorter time budgets. Contexts C4 and C5 are included to test sensitivity to sudden UAV and missile threats under more constrained time budgets. Because the ballistic-threat context is comparatively stable (launch location are relatively known), no additional ballistic-threat scenario is added to limit respondent burden. Trip purpose varies randomly within each block.

Table 1. Contextual attributes and levels in the SP experiment

| Attributes | Levels |
| --- | --- |
| Travel mode | driving (block 1),<br>transit – on board (block 2),<br>transit – at stop (block 3) |
| Threat type | UAV, ballistic, missile |
| Time in shelter (min.) | 15, 30, 60 or more |
| Time budget [time until hit] (min.) | 5, 10, 15, 20 |
| Trip purpose | work, discretionary |

**C1:** threat type = UAV - time budget = 20 min - time in shelter = 60 min
**C2:** threat type = ballistic - time budget = 15 min - time in shelter = 15 min
**C3:** threat type = missile - time budget = 10 min - time in shelter = 30 min
**C4:** threat type = UAV - time budget = 5 min - time in shelter = 30 min
**C5:** threat type = missile - time budget = 5 min - time in shelter = 60 min

The sheltering alternatives are described using five attributes: time to shelter, shelter capacity, comfort, inclusivity, and shelter rating. Time to shelter refers to the estimated time required to reach the shelter from the traveler’s current location or travel situation after receiving the alert. Shelter capacity indicates the approximate number of people the shelter can accommodate and reflects the potential scale of the facility. Comfort describes the expected physical condition and usability of the sheltering environment, ranging from basic to higher-quality conditions. Inclusivity indicates whether the shelter is designed to accommodate people with diverse mobility and accessibility needs. Shelter rating provides a general signal of the shelter’s perceived quality, reliability, and suitability for protection during the alert.

The levels of these attributes are alternative-specific, reflecting the different characteristics of the four shelter types. **Table 2** summarizes the attribute levels used for each sheltering alternative. The levels marked with an asterisk indicate the attribute levels that are presented in C1, the first scenario of each travel-mode block. Thus, each block begins with the same shelter-attribute configuration under the C1 context, allowing the design to maintain a common reference point across driving, transit-on-board, and transit-at-stop conditions. For simple shelter, in the C1 reference scenario, the attributes are specified as a simple shelter with a 10-minute access time, with capacity for 100 people, advanced comfort, no inclusivity, and a low rating. Then, time to shelter varies between 5 and 10 minutes. Capacity varies between 50, 100, and 200 people. Comfort is represented by basic and advanced levels, while inclusivity indicates whether the shelter is inclusive or not. Shelter rating varies between low, medium, and high.

For civil protection structure, the reference in C1 is represented as a shelter requiring 20 minutes to reach, with capacity for 200 people, basic comfort, inclusive design, and a medium rating. Time to shelter varies across 5, 10, and 20 minutes, reflecting the possibility that more formal protective infrastructure may require longer access time. Capacity varies between 30, 100, and 200 people. Comfort includes basic and highest levels, inclusivity varies between yes and no, and shelter rating varies across low, medium, and high.

For the dual-use facility, the reference in C1 is specified as a 15-minute access time option with capacity for 1000 people, with the highest comfort, inclusive design, and a high rating. This represents a large, well-equipped facility such as theater that serves a normal everyday function but can accommodate a large number of people as a relatively comfortable and accessible shelter. Time to shelter varies across 5, 10, and 15 minutes. Capacity has a wider range than the other alternatives, varying from 30 to 1000 people, reflecting the diversity of dual-use facilities such as small commercial premises, public buildings, or large institutional spaces. Comfort varies between basic and highest levels, inclusivity varies between yes and no, and rating varies across medium and high in the actual SP scenarios.

Lastly, the reference shelter stop is specified as a 5-minute access time option with capacity for 40 people, basic comfort, no inclusivity, and a low rating. Time to shelter varies across 5, 10, and 15 minutes. Capacity varies across 40, 50, 100, 175, 200, and 400 people, reflecting the more heterogeneous capacity of shelter-stop facilities. Comfort varies between basic and highest levels, inclusivity varies between yes and no, and rating varies across low, medium, and high. **Figure 1** provides an example of SP illustrating how respondents are asked to choose among shelter alternatives and the continuing trip option under a defined travel and threat context.

Table 2. Shelter attributes and levels in SP experiment

| Shelter alternative | Attributes | Levels |
| --- | --- | --- |
| Simple shelter | time to shelter | 5 min; 10 min* |
| | shelter capacity | 50; 100*; 200 people |
| | comfort | basic; advanced* |
| | inclusivity | yes; no* |
| | shelter rating | low*; medium; high |
| Civil protection structure | time to shelter | 5 min; 10 min; 20 min* |
| | shelter capacity | 30; 100; 200* people |
| | comfort | basic*; highest |
| | inclusivity | yes*; no |
| | shelter rating | low; medium*; high |
| Dual-use facility | time to shelter | 5 min; 10 min; 15 min* |
| | shelter capacity | 30; 50; 100; 150; 1000* people |
| | comfort | basic; highest* |
| | inclusivity | yes*; no |
| | shelter rating | medium; high* |
| Shelter stop | time to shelter | 5 min*; 10 min; 15 min |
| | shelter capacity | 40*; 50; 100; 175; 200; 400 people |
| | comfort | basic*; highest |
| | inclusivity | yes; no* |
| | shelter rating | low*; medium; high |

**Notes:** (1) * indicates the attribute level presented in C1, the first scenario of each travel-mode block

Question: You were driving a car to work when a UAV threat was announced. The approximate time budget you have is **20 minutes**. The potential time you would spend in the shetler is **more than one hour**. You can use one of four shelters or continue your trip. What will you do?

**Shelter characteristics**

| Criteria | Shelter A | Shelter B | Shelter C | Shelter D |
|---|---|---|---|---|
| **Type of shelter** | Simplest shelter (e.g., a shelter in a residential building) | Civil defense structure with radiation protection | Dual-use facility (e.g., metro, underground parking, etc.) | Shelter-stop |
| **Level of protection** | From fragments | From direct hit | From direct hit | From fragments |
| **Time to shelter, min** | 10 | 20 | 15 | 5 |
| **Shelter capacity, persons** | 100 | 200 | 1000 | 40 |
| **Inclusivity** | No | Yes | No | Yes |
| **Comfort level in shelter** | Enhanced | Basic | Highest | Basic |
| **Shelter rating** | Low | Medium | High | Low |

**Response options**

- I will go to **Shelter A**
- I will go to **Shelter B**
- I will go to **Shelter C**
- I will go to **Shelter D**
- I will **continue my trip (take the risk)**

Figure 1. Example stated-preference shelter choice scenario

## 4. Independent Availability Logit (IAL) with Latent Variable (LV)

The model follows the formulation of the Independent Availability Logit (IAL) model with extended capacity to capture the effect of latent variable (LV) in the choice-set generation process (Ben-Akiva and Boccara 1995). The model jointly represents choice-set generation and conditional sheltering choice. Conventional discrete choice models typically assume that the analyst can specify the choice set a priori. In many decision contexts, however, the process by which alternatives enter the individual’s effective choice set is itself latent and can be inferred only with uncertainty (Ben-Akiva and Boccara 1995). This issue is particularly important for sheltering decisions during travel. In this context, availability depends on more than whether a sheltering option physically exists. A shelter may be present but still remain behaviorally unavailable to a traveler. Spatial proximity alone falls short of guaranteeing practical relevance. For example, a nearby shelter may fail to enter the traveler’s operational choice set because the traveler is driving, because the perceived quality of the shelter is inadequate, or because latent attitudes discourage interruption of the ongoing trip. Motivated by this, this study extends the IAL framework by allowing the availability of each sheltering alternative to be influenced by characteristics of the choice context, individual-specific random error and latent variable, $LV_n$. By conditioning the availability function on individual-specific random variables, the model allows common latent factor to influence the perceived availability of alternatives under consideration while retaining a tractable choice-set generation structure.

## 4.1 Multiple Indicator Multiple Cause (MIMIC) Model

The latent variables $\mathrm{LV_n}$ is specified using a structural equation and a measurement equation. The error terms are assumed to follow normally distributed error terms, with $\zeta_n \sim N(0, \psi)$ and $\nu_n \sim \mathrm{MV}N(0, \Theta)$.

$$\mathrm{LV_n} = \tau_0 + \tau_1{'}\mathrm{X_n} + \zeta_\mathrm{n} \tag{1}$$

$$\mathrm{a_n} = \Lambda_0 + \Lambda_1 \mathrm{LV_n} + \nu_\mathrm{n} \tag{2}$$

where,

| | |
|---|---|
| $\mathrm{LV}_n$ | is the vector of latent variables for individual $n$ |
| $a_n$ | is the vector of observed attitudinal indicators for individual $n$ |
| $X_n$ | is the vector of characteristics of person $n$ |
| $\tau_0$ | is the constant in the structural model |
| $\tau_1$ | is the vector of parameters in the structural model |
| $\lambda_0$ | is the vector of constants in the measurement model |
| $\Lambda_1$ | is the vector of parameters in the measurement model |
| $\zeta_n$ | is the error term $\sim N(0, \psi)$, $\psi$ is variance |
| $\nu_n$ | is the vector of error term $\sim MVN(0, \Theta)$, $\Theta$ is covariance matrix specified as diagonal |

Substitute **Equation 1** into **Equation 2**:

$$a_n = \Lambda_0 + \Lambda_1(\tau_0 + \tau_1' X_n) + \Lambda_1 \zeta_n + \nu_n \tag{3}$$

Therefore, the joint probability density function of observing $a_n$ is:

$$f(a_n \mid X_n) = \mathrm{MVN}_D[\Lambda_0 + \Lambda_1(\tau_0 + \tau_1' X_n), \Lambda_1 \psi \Lambda_1' + \Theta] \tag{4}$$

$D$ is the total number of indicators observed for each individual. $\mathrm{D} = 3$ in this study.

## 4.2 Probabilistic choice set generation component with latent variables

The unconditional probability for an individual $n$ choosing an alternative $j$ when considering probability choice set formation follows the Manski (1977) equation:

$$\mathrm{Pr_n(j)} = \sum_{\mathrm{C_n} \in \mathrm{G_n}} \mathrm{Pr_n(j \mid C_n)\, Pr_n(C_n)} \quad \text{for } \mathrm{j} \in \mathrm{M_n} \tag{5}$$

where ,

| | |
|---|---|
| $C_n$ | is the consideration set by individual $n$ |
| $G_n$ | is the set of all non-empty subsets of $M_n$ |
| $M_n$ | is choice set deterministically feasible for individual $n$, $M_n \subseteq M$ |
| $M$ | is the universal choice set |
| $\mathrm{Pr}_n(\mathrm{C_n})$ | is the probability that individual considers $\mathrm{C_n}$ given $M_n$ |

In this study, $M_n$ and $M$ are equivalent because all shelter types and the option to continue the trip are assumed to be deterministically feasible for all individuals in the SP experiment. The calculation of $Pr_n(j)$ requires exclusive consideration of all possible choice set combinations. With $M_n$ alternatives in the SP scenario, the calculation evaluates $2^{M_n} - 1$ cases.

Given the latent variable ($\mathrm{LV_n}$) that capture individuals’ perception in the choice-set generation component, the choice probability $\mathrm{Pr_n(j|LV_n)}$ becomes:

$$\mathrm{Pr_n(j|LV_n)} = \sum_{\mathrm{C_n \in G_n}} \mathrm{Pr_n(j \mid C_n) Pr_n(C_n|LV_n)} \quad \text{for } \mathrm{j \in M_n} \tag{6}$$

$\mathrm{A_{jn}}$ is the availability indicator (dummy variable 0 or 1) that alternative $j$ is in individual $n$’s choice set. $A_{jn} = 1$ means the alternative is available in the choice set and vice versa. For individual $n$ with latent variable $LV_n$, $A_{jn}|\mathrm{LV_n}$ follows:

$$\begin{aligned} &\mathrm{Pr}_n(\mathrm{A_{jn}} = 1|\mathrm{LV_n}, \eta_n) \\ &= \frac{1}{1 + \exp\{-[\alpha_{0,\mathrm{j}} + \alpha_{\mathrm{LV,j}}\mathrm{LV_n} + \delta_\mathrm{j}{}'\mathrm{S_n} + (\gamma_{0,j} + \gamma_j{}'\mathrm{S_n})\eta_n]\}} \quad \text{for } \mathrm{j \in M_n} \end{aligned} \tag{7}$$

where,

| | |
|---|---|
| $LV_n$ | is the latent variable |
| $S_n$ | is the vector of variables that describes the characteristics of the choice context |
| $\eta_n$ | is the random error term $\sim N(0,1)$ |
| $\alpha_{0,j}$ | is he constant for alternative $j$ |
| $\alpha_{LV,j}$ | is the estimated parameter for $\mathrm{LV_n}$ |
| $\delta_j$ | is the vector of estimated parameters for $\mathrm{S_n}$ |
| $\gamma_{0,j}$ | is the constant captures mean effect of unobserved heterogeneity |
| $\gamma_j$ | is the vector captures the interaction between unobserved heterogeneity and choice context |

Following Swait and Ben-Akiva (1987) and Ben-Akiva and Boccara (1995), the probability that $C_n$, where $C_n \in G_n$, is in individual $n$’s choice set is:

$$\mathrm{Pr_n(C_n|LV_n}, \eta_n) = \frac{\prod_{\mathrm{i \in C_n}} \mathrm{Pr_n(A_{jn}} = 1|\mathrm{LV_n}) \prod_{l \notin \mathrm{C_n}} \mathrm{Pr_n(A_{ln}} = 0|\mathrm{LV_n})}{1 - \prod_{\mathrm{j \in M_n}} \mathrm{Pr_n(A_{jn}} = 0|\mathrm{LV_n})} \tag{8}$$

The assumption in **Equation 8** is that availability $A_{jn}$ is conditionally independent based on random variables $\mathrm{LV_n}$ and $\eta_n$.

## 4.3 Discrete choice component

For individual $n$, the total utility $U_{jn}$ of a choice alternative $j$ under the Random Utility Maximization (RUM) framework follows:

$$\mathrm{U_{jn}} = \beta_\mathrm{j}{}'\mathrm{Y_{jn}} + \xi_{\mathrm{jn}} + \varepsilon_{\mathrm{jn}}, \qquad \mathrm{j \in M_n} \tag{9}$$

where,

| | |
|---|---|
| $Y_{jn}$ | is the vector of variables describing attributes of each alternative $j$ for individual $n$ |
| $\beta_j$ | is the vector of estimated parameters |
| $\xi_{\mathrm{jn}}$ | is individual-specific random errors, with $\xi_{\mathrm{jn}} \sim N(0, \sigma^2_{\xi,\mathrm{j}})$ |

$\varepsilon_{jn}$ is the random error terms following independent and identically distributed Gumbel distribution for individual $n$

Following the logit formulation, the choice probability $\Pr(\mathrm{j} \mid \mathrm{C_n})$ of observing choosing alternatives $j$ in a particular choice scenario with their individualized choice set $C_n$ is defined as:

$$\mathrm{Pr_n(j \mid C_n)} = \frac{\exp\left(\mu\left(\beta_j{}'Y_{jn} + \xi_{jn}\right)\right)}{\sum_{j \in C_n} \exp\left(\mu\left(\beta_j{}'Y_{jn} + \xi_{jn}\right)\right)} \tag{10}$$

$\mu$ is the scale parameter of distribution of random error term.

## 4.4 Likelihood function for SP choices

In the SP choice experiment, each respondent faces total number of $P$ choice scenarios. Given $\mathrm{LV_n}$ also enters the systematic utility in the choice mode, **Equation 6** for each scenario $p$ becomes:

$$\mathrm{Pr_{pn}(j | LV_n)} = \sum_{\mathrm{C_{pn} \in G_n}} \mathrm{Pr_{pn}(j \mid C_{pn}, LV_n) Pr_{pn}(C_{pn} | LV_n)} \quad \text{for } \mathrm{j \in M_n} \tag{11}$$

Moreover, $S_{pn}$ denotes the vector corresponding to the specific context (e.g., threat type, travel mode while the alert is received, etc.) to choice scenario $p$. Therefore, **Equation 7** and **8** become:

$$\begin{aligned} &\mathrm{Pr(A_{jpn} = 1 | LV_n, \eta_{\mathit{n}})} \\ &= \frac{1}{1 + \exp\{-[\alpha_{0,j} + \alpha_{LV,j} \mathrm{LV_n} + \delta_j{}'\mathrm{S_{pn}} + (\gamma_{0,j} + \gamma_j{}'\mathrm{S_{pn}})\eta_n]\}} \quad \text{for } \mathrm{j \in M_n} \end{aligned} \tag{12}$$

$$\mathrm{Pr_{pn}(C_{pn} | LV_n, \eta_{\mathit{n}})} = \frac{\prod_{\mathrm{j \in C_{pn}}} \mathrm{Pr_{pn}(A_{jpn} = 1 | LV_n, S_{pn})} \prod_{l \notin \mathrm{C_n}} \mathrm{Pr_{pn}(A_{lpn} = 0 | LV_n, S_{pn})}}{1 - \prod_{\mathrm{j \in M_n}} \mathrm{Pr_{pn}(A_{jpn} = 0 | LV_n, S_{pn})}} \tag{13}$$

Likewise, the discrete choice component also accounts for total utility and conditional probability given choice set $C_{pn}$ for each scenario $p$:

$$\mathrm{U_{pjn}} = \beta_j{}'\mathrm{Y_{pjn}} + \xi_{\mathrm{jn}} + \varepsilon_{\mathrm{pjn}}, \qquad \mathrm{j \in M_n} \tag{14}$$

$$\mathrm{Pr_{pn}(j \mid C_{pn})} = \frac{\exp\left(\mu\left(\beta_j{}'\mathrm{Y_{pjn}} + \xi_{\mathrm{jn}}\right)\right)}{\sum_{\mathrm{j \in C_{pn}}} \exp\left(\mu\left(\beta_j{}'\mathrm{Y_{pjn}} + \xi_{\mathrm{jn}}\right)\right)} \tag{15}$$

As a result, for individual $n$ with total number of $P$ observed SP choices, the likelihood for the simultaneous estimator takes the integral of the choice probability multiply by indicator probability over the distribution of latent variables:

$$\begin{aligned} \mathrm{L_{simultaneous,n}} = \int_{\xi_n} \int_{\eta_n} \int_{\mathrm{LV_n}} &\prod_{\mathrm{p=1}}^{\mathrm{P}} \left[ \sum_{\mathrm{C_{pn} \in G_n}} \mathrm{Pr_{pn}(j_{pn} \mid C_{pn}) Pr_{pn}(C_{pn} | LV_n, \eta_n)} \right] \\ &\times \mathrm{f(a_n | LV_n) f(LV_n | X_n)} \phi(\eta_n) \mathrm{f}(\xi_n) \mathrm{dLV_n d}\eta_n \mathrm{d}(\xi_n) \end{aligned} \tag{16}$$

where $\mathrm{j_{pn}}$ is the chosen alternative for individual $n$ in SP scenario $p$; $\phi(\eta_n)$ is the standard normal probability density function. The likelihood function is approximated with maximum likelihood simulation with 40,000 Halton draws. The model in this study is estimated using JAX for automatic differentiation and the L-BFGS-B algorithm in SciPy for optimization.

# 5. Results

This section presents the empirical results of the survey analysis and shelter choice model. It first reports the Multiple Indicator Multiple Cause (MIMIC) model used to identify the Accessibility–Safety latent variable. It then reports the choice-set and choice components of the proposed IAL-LV model.

## 5.1 Sampling & descriptive statistics

The empirical sample for this study comprises 401 valid responses from Kharkiv, Ukraine, collected between August and October 2025. The study was conducted under the ethical approval at the O. M. Beketov National University of Urban Economy in Kharkiv (Ukraine). Participation was voluntary and anonymous. The survey adopted convenience sampling and was advertised through social media. Respondents participated on a voluntary basis through an online survey instrument. No monetary compensation was provided. **Table 3** summarises the key socio-demographic characteristics of the sample compared to 2021 Ukraine Census (State Statistics Service of Ukraine 2021).

Table 3. Descriptive statistics of the sample (N = 401)

| Variables | Category | Share | 2021 Ukraine Census |
| --- | ---: | ---: | ---: |
| Gender | male | 50.4% | 47.2% |
| | female | 49.6% | 52.8% |
| Age group | 14–17 | 7.2% | 5.60% |
| | 18–24 | 24.7% | 15.9% |
| | 25–40 | 28.4% | 25.7% |
| | 41–60 | 22.2% | 25.0% |
| | 61–74 | 9.5% | 10.1% |
| | 75 and older | 8.0% | 5.9% |
| Disability (special needs for mobility) | yes | 7.2% | 5.6% |
| | no | 92.8% | 94.4% |
| Car ownership | yes | 40.1% | 34.3% |
| | no | 59.9% | 65.7% |
| Phone alert use | yes | 82.8% | |
| | no | 17.2% | |
| **SP Scenarios** | | **Choices** | |
| Simple shelter | | 10.0% | |
| Civil protection structure | | 10.1% | |
| Dual-use facility | | 32.1% | |
| Shelter stop | | 8.6% | |
| Continuing trip | | 39.2% | |

The sample is broadly balanced by gender and concentrated in the active traveling-age population. Men account for 50.7% of respondents and women for 49.3%. The largest age groups are 25–40 years (28.3%) and 18–24 years (24.6%), followed by 41–60 years (22.4%). A large majority of respondents report using phone to receive air-raid alerts (83.0%), while 39.9% report access to a car. These characteristics are substantively useful for this study because they describe a population that is plausibly exposed to everyday urban travel and therefore to in-motion protective decisions during alerts.

## 5.2 Latent attitudinal variables

Respondents were asked to provide ratings (from 1 to 10) for factors that would influence their sheltering choice. The list of factors includes distance, time to shelter, safety (level-of-protection), comfort, inclusiveness, rating, travel mode, threat type and time in shelter. Exploratory factor analysis is conducted to identify possible latent factors. A three-factor solution is retained based on both statistical and behavioral considerations. The incremental improvement from two to three factors is substantially greater than that obtained by adding a fourth factor. Moving from two to three factors improved the log-likelihood by 124.2 and reduced (Akaike Information Criterion) AIC and Bayesian Information Criterion (BIC) by 234.5 and 206.4, respectively. In contrast, adding a fourth factor improved the log-likelihood by only 15.8 and reduced AIC by 19.6, while BIC increased by 4.5. The fourth factor therefore provided only limited additional explanatory value relative to its added complexity. Together with the clearer simple structure and parallel-analysis results, this pronounced diminishing return supports retention of the three-factor solution. Moreover, the three-factor solution produce a clear simple factor structure, distinguishing Accessibility-Safety, Shelter Quality–Suitability, and Situational Threat Context.

**Table 4** shows that respondents place the greatest weight on distance, time to shelter, and safety (i.e., level of protection offered by the shelter). The subsequent assessment of measurement properties show that Accessibility-Safety demonstrates sufficiently strong convergent validity to justify carry-forward into the behavioral modeling analysis. The other two constructs show acceptable internal consistency but weaker convergent validity ($AVE < 0.5$). Therefore, only Accessibility–Safety is retained for the subsequent behavioral model and the other two factors are excluded operational latent variables for further analysis.

Table 4. Factor Structure and Validity Tests

| Latent factors & Observed indicators | Mean | S.D. | Factor loading | Cronbach's alpha | Composite reliability |
| --- | --- | --- | --- | --- | --- |
| Accessibility-Safety | | | | | |
| Distance | 7.37 | 2.96 | 0.886 | 0.885 | 0.841 |
| Time to shelter | 6.93 | 2.91 | 0.857 | | |
| Safety (level-of-protection) | 6.84 | 2.88 | 0.645 | | |
| Quality–Suitability | | | | | |
| Comfort | 5.15 | 2.83 | 0.882 | 0.711 | 0.71 |
| Inclusiveness | 4.40 | 3.05 | 0.618 | | |
| Shelter rating | 3.31 | 2.60 | 0.468 | | |
| Situation-Context | | | | | |
| Travel mode | 4.11 | 2.95 | 0.679 | 0.741 | 0.7 |
| Threat type | 5.53 | 3.22 | 0.676 | | |
| Potential time in shelter | 4.69 | 3.1 | 0.632 | | |
| Latent constructs | No. of items | AVE | Discriminant validity | | |
| Accessibility-Safety | 3 | 0.642 | **0.801** | | |
| Shelter Quality–Suitability | 3 | 0.470 | 0.472 | **0.686** | |
| Situational Threat Context | 3 | 0.438 | 0.468 | 0.372 | **0.662** |

Notes: S.D. = standard deviations; AVE = average variance extracted; square root values of AVE are bolded

### 5.3 Shelter choice model results

**Table 5** summarizes the goodness-of-fit statistics for the full IAL-LV model and the performance of the choice and MIMIC components. The full IAL-LV model achieves adjusted pseudo-$R^2$ of 0.330 indicates a considerable model fit relative to the null specification after accounting for model complexity. The measurement component of the MIMIC model also demonstrates reasonable explanatory power of the Accessibility–Safety (AS) latent variable on the indicators. Together with the positive and statistically significant factor loadings, these results support the relevance of all three indicators in measuring the underlying AS construct. The indicator-specific pseudo-$R^2$ values are 0.819 for distance, 0.776 for time to shelter, and 0.556 for perceived safety. The structural component achieves a pseudo-$R^2$ of 0.202, indicating that observed socioeconomic characteristics explain a meaningful but incomplete proportion of individual heterogeneity in AS. This finding is consistent with the nature of latent attitudes and perceptions, which are only partially determined by observable socioeconomic characteristics, with additional variation attributable to unobserved individual factors (Ben-Akiva et al., 2002; Bhat and Dubey, 2014).

Table 5. Summary of model performance

| Statistics | IAL-LV |
| --- | ---: |
| **Full IAL-LV** | |
| Number of individuals | 401 |
| Number of estimated parameters | 64 |
| Joint log-likelihood (full) | -8428.6 |
| Joint log-likelihood (null) | −12,672.2 |
| Pseudo-$R^2$ | 0.335 |
| Adjusted pseudo-$R^2$ | 0.330 |
| Akaike information criterion (AIC) | 16985.3 |
| **Choice Model** | |
| Log-likelihood (full) | -5821.5 |
| Log-likelihood (null) | -9,680.8 |
| Pseudo-$R^2$ | 0.399 |
| Adjusted pseudo-$R^2$ | 0.395 |
| Akaike information criterion (AIC) | 11,717.1 |
| **MIMIC** | |
| Indicator Pseudo-$R^2$ - distance | 0.819 |
| Indicator Pseudo-$R^2$ - time | 0.776 |
| Indicator Pseudo-$R^2$ - safety | 0.556 |
| Structural model Pseudo-$R^2$ | 0.202 |

### 5.42 MIMIC model results

**Table 6** presents the estimation results of the multiple-indicator multiple-cause (MIMIC) model used to identify the Accessibility–Safety (AS) latent variable. This construct captures the extent to which individuals consider shelter accessibility and protective effectiveness important when responding to an alert. A higher value of AS indicates that an individual places greater importance on shorter distances and travel times to reach a shelter and higher levels of protection offered by that shelter.

The measurement-model results support this interpretation. All three indicators exhibit positive factor loadings with the loading for distance normalized to one for model identification. All indicators are centered by subtracting their respective sample means before estimation. The relatively smaller loading for safety suggests that accessibility-related considerations are more strongly associated with the latent construct.

The structural component identifies several sources of systematic heterogeneity in AS. Men exhibit significantly lower levels of AS than women. Employment and student status are also associated with AS. Relative to retired respondents, employed individuals, business owners, unemployed respondents, and students generally exhibit higher levels of AS. Age represents another important source of heterogeneity. Relative to respondents aged 75 years or older, all younger age groups exhibit significantly lower levels of AS, with the magnitude of these differences generally greater for younger and middle-aged respondents than for those aged 61–74 years. This suggests that the oldest respondents place relatively greater importance on shelter accessibility and protective safety. In contrast, education level, disability status, household size, and car availability do not exhibit statistically significant associations with AS at the 5% level. The structural-model pseudo-$R^2$ of 0.202, together with the estimated structural disturbance, indicates that substantial variation in AS remains unexplained by the observed socioeconomic characteristics.

Table 6. Estimation results of the MIMIC model

| **Parameters** | **Estimates (SE)** |
| --- | ---: |
| **Measurement model** | |
| Loading - distance | 1 |
| Loading - time | 0.960 (0.030) |
| Loading - safety | 0.802 (0.043) |
| Ln (SD) - distance | 0.227 (0.095) |
| Ln (SD) - time | 0.318 (0.108) |
| Ln (SD) - safety | 0.648 (0.063) |
| **Structural model** | |
| Constant | 0.541 (0.542) |
| Ln (SD) | 0.869 (0.049) |
| **Gender** | |
| Male | -0.657 (0.285) |
| Female | - |
| **Employment & student status** | |
| Employed (full- or part-time) | 4.890 (0.827) |
| Business owner | 5.340 (0.934) |
| Unemployed | 5.852 (0.880) |
| Retired | - |
| Post-secondary student | 4.528 (0.927) |
| Secondary student | 4.123 (1.252) |
| Vocational education student | 1.929 (0.990) |
| **Education level** | |
| Bachelor’s degree | 0.125 (0.401) |
| Master’s degree | -0.064 (0.456) |
| Vocational diploma or no degree | - |
| **Disability status** | |
| Yes | -0.365 (0.642) |
| No | - |
| **Household size** | |
| Household size = 1 | - |
| Household size = 2 | -0.541 (0.451) |
| Household size = 3 | 0.193 (0.440) |
| Household size = 4 | -0.451 (0.492) |
| Household size ≥ 5 | -0.839 (0.607) |
| **Car availability** | |
| Yes | 0.290 (0.342) |
| No | - |
| **Age group** | |
| 14–17 | -4.303 (1.214) |
| 18–24 | -4.675 (0.990) |
| 25–40 | -4.942 (1.012) |
| 41–60 | -4.339 (0.972) |
| 61–74 | -2.684 (0.833) |
| 75 or older | - |

### 5.4.1 Choice model results

The SP design provides limited independent variation across several attributes, preventing their effects from being estimated separately without substantial collinearity. Accordingly, the model estimates access pressure (defined as the ratio of time to shelter to time budget) as a continuous variable, while the remaining shelter and alert characteristics are represented by profile dummy variables. Each profile captures an identifiable combination of attribute levels included in the experiment. The associated coefficients should therefore be interpreted as the joint effect of the full attribute combination relative to the corresponding reference profile, which differs from the marginal effect of any individual attribute. **Table 7** summarizes the profiles and their interpretations.

Table 7. Shelter profiles represented by profile dummy variables

| Profile | Attribute combination | Profile label | Interpretation |
| --- | --- | --- | --- |
| Profile 1 | Capacity = 100; advanced comfort; no inclusivity; high rating | High-rate, comfortable **simple shelter** | Represents a moderately sized simple shelter with relatively good comfort and reputation, but without inclusive design. |
| Profile 2 | Capacity = 100; high comfort; no inclusivity; medium rating | Moderate-quality **civil protection structure** | Represents a moderately sized formal shelter with good comfort, but only a medium rating and no inclusive design. |
| Profile 3 | Capacity = 1,000; highest comfort; highest rating | Large high-quality **dual-use facility** | Represents a large and highly regarded dual-use facility offering a high level of comfort. Examples include theatre, metro concourse, large school, sports facility, or cultural center. |
| Profile 4 | Capacity < 100 | Small-capacity **dual-use facility** | Represents a small dual-use facility with limited sheltering capacity, such as shop, pharmacy, cafe, or small community room. |
| Profile 5 | High rating; basic comfort; no inclusivity | High-rate **shelter stop** | Represents a shelter stop with a favorable rating despite basic comfort and the absence of inclusive design. |
| Profile 6 | Capacity > 100; basic comfort; no inclusivity | Large but basic **shelter stop** | Represents a relatively high-capacity shelter stop that provides only basic comfort and no inclusive design. |

The results of the choice component of IAL-LV are presented in **Table 8**. Access pressure has a negative coefficient in the IAL-LV choice model. It is defined as the ratio of the time required to reach a shelter to the estimated time remaining until impact. It provides evidence that shelters become less attractive as the access journey consumes a larger proportion of the available time before the anticipated strike. This finding is consistent with the expectation that respondents evaluate shelter accessibility relative to the urgency of the threat rather than solely in terms of absolute travel time.

The estimated shelter-profile effects reveal systematic differences in preferences within shelter categories. For simple shelters, the high-rated, comfortable profile (Profile 1) has a positive and statistically significant coefficient indicating preference over reference configuration. The negative and statistically significant coefficients for both large, high-quality dual-use facilities (Profile 3) and small-capacity dual-use facilities (Profile 4) suggest that intermediate-capacity configurations may be relatively more attractive to respondents. Given the capacity levels considered in the experiment, facilities accommodating approximately 100–150 people may represent a potentially preferred configuration. However, because the estimated profile effects capture combinations of facility attributes rather than capacity alone, this finding should be interpreted as suggestive rather than as evidence of an optimal capacity range. Similarly, for shelter stops, respondents prefer large but basic profile (Profile 6) compared to the reference shelter-stop configuration. Taken together, the profile results demonstrate that shelter type alone does not fully describe travelers’ preferences; the specific configurations of facilities also influence their relative attractiveness.

Finally, the estimated standard deviations of the alternative-specific random effects indicate substantial unobserved heterogeneity in shelter utility. The results suggest that evaluations of shelter stops and simple shelters exhibit greater residual variability after accounting for the observed profiles and access pressure.

Table 8. Estimation results of the choice component of IAL-LV (reference = continuing trip)

| Parameters | Estimates (SE) |
| --- | --- |
| **Simple shelter** | |
| Constant | -9.878 (1.032) |
| Profile 1: high-rate comfortable simple shelter | 2.148 (0.397) |
| **Civil protection structure** | |
| Constant | -6.050 (0.648) |
| Profile 2: moderate-quality civil protection structure | -2.916 (0.725) |
| **Dual-use facility** | |
| Constant | -5.947 (0.726) |
| Profile 3: large, high-quality dual-use facility | -0.998 (0.464) |
| Profile 4: small-capacity dual-use facility | -1.402 (0.302) |
| **Shelter stop** | |
| Constant | -6.458 (0.833) |
| Profile 5: high-rate basic shelter stop | -1.450 (0.469) |
| Profile 6: large but basic shelter stop | 0.916 (0.418) |
| **Generic variables (all shelter alternatives)** | |
| Access pressure (time to shelter / time budget) | -0.645 (0.307) |
| **Random error $\xi_n$ (standard deviation)** | |
| Simple shelter | 3.102 (0.589) |
| Civil protection structure | 1.658 (0.399) |
| Dual-use facility | 1.949 (0.546) |
| Shelter stop | 3.404 (0.625) |

### 5.4.2 Choice-set model results

The estimation results of the choice-set generation component of the IAL-LV model are presented in **Table 9**. Overall, the results demonstrate that probabilistic choice-set formation is associated with the Accessibility–Safety (AS) latent variable, observable travel and threat conditions, and unobserved heterogeneity. Importantly, the estimated AS effects differ in both magnitude and direction across alternatives, indicating that stronger concern for shelter accessibility and protective effectiveness does not uniformly increase the propensity to consider all shelter types. The results show that the AS construct differentiates how individuals perceive the feasibility or relevance of alternative protective responses. Individuals who attach greater importance to accessibility and safety are less likely to consider simple shelters and shelter stops, while being more likely to consider dual-use facilities and continuing their trips. One possible interpretation is that individuals with higher AS place greater emphasis on the perceived adequacy of available options and may therefore be more selective about the shelters they consider. However, the positive association between AS and continuing the trip should not be interpreted as evidence that these individuals necessarily regard travel continuation as safer. Rather, it demonstrates that concern for accessibility and protection does not translate uniformly into shelter consideration.

The contextual attributes are specified for the continuing-trip alternative, as they describe the circumstances under which respondents decide whether to proceed with their ongoing trips. The estimated effect of work-related travel is positive but not statistically significant, providing insufficient evidence of a systematic effect of trip purpose on the propensity to consider continuing the trip. Relative to driving, being on board transit has a small and statistically insignificant negative main effect, whereas waiting at a transit stop has a negative and statistically significant coefficient. This indicates that travelers waiting at transit stops are less inclined to consider trip continuation than travelers who are driving their cars. The significant interactions of the unobserved component with both transit-on-board and transit-at-stop conditions indicate additional variation in continuation propensity across travel modes. Such variation could be associated with differences in transit service conditions, uncertainty regarding service continuation, or individual constraints.

Alert type also has significant associations with the availability propensity of continuing the trip. Relative to ballistic threats, UAV alerts have a positive main effect, whereas missile alerts have a negative main effect. This pattern is consistent with the possibility that respondents perceive continuing their journeys as less feasible under missile threats, potentially reflecting differences in perceived threat severity. The estimated interactions with the unobserved component are significant for both UAV and missile alerts, with the largest coefficient associated with missile threats. This indicates particularly substantial sensitivity of the latent continuation propensity to unobserved factors under missile threats. However, because these contextual variables interact with the random component, the results suggest that travel mode and threat type jointly shape both the systematic and heterogeneous components of perceived trip-continuation availability.

The significant interaction involving a 30-minute expected shelter duration further suggests that the relationship between sheltering context and trip continuation varies with unobserved factors. Overall, the results demonstrate that perceived choice-set formation is not determined solely by the physical presence of alternatives. It is also shaped by heterogeneous attitudes toward accessibility and safety, the immediate travel context, and unobserved individual responses to threat conditions. The results reflect greater heterogeneity in individual responses to high-severity threats, potentially arising from differences in risk tolerance, or other factors not captured by AS.

Table 9. Estimation results of the choice-set generation component (IAL-LV)

| Parameter | Estimates (SE) |
| --- | ---: |
| **Simple shelter** | |
| Constant | 2.288 (1.134) |
| Accessibility-Safety | -1.236 (0.384) |
| **Civil protection structure** | |
| Constant | -0.444 (0.275) |
| Accessibility-Safety | -0.082 (0.045) |
| **Dual-use facility** | |
| Constant | 5.750 (0.974) |
| Accessibility-Safety | 0.603 (0.142) |
| **Shelter stop** | |
| Constant | -0.712 (0.194) |
| Accessibility-Safety | -0.176 (0.064) |
| **Continuing trip** | |
| Constant | -1.082 (0.221) |
| Accessibility-Safety | 0.496 (0.089) |
| Trip purpose = work (ref. = non-work) | 0.131 (0.156) |
| Travel mode = transit - on board (ref. = driving) | -0.039 (0.177) |
| Travel mode = transit - at stop (ref. = driving) | -1.005 (0.202) |
| Time in shelter = 30 min | 0.090 (0.148) |
| Alert type = UAV | 1.147 (0.178) |
| Alert type = Missile | -1.154 (0.314) |
| Main effect $\eta_n$ | 2.967 (0.339) |
| $\eta_n$ × Travel mode = transit - on board | 1.412 (0.495) |
| $\eta_n$ × Travel mode = transit - at stop | 1.404 (0.442) |
| $\eta_n$ × Time in shelter = 30 | -1.508 (0.474) |
| $\eta_n$ × Alert type = UAV | 1.345 (0.524) |
| $\eta_n$ × Alert type = Missile | 3.557 (0.671) |

**Figure 2** presents the distributions of alternative-specific availability probabilities estimated from the IAL-LV model. The results reveal substantial differences in perceived availability across shelter types and continuing the trip. Dual-use facilities exhibit a highly concentrated distribution near one, indicating that this alternative is considered available with a very high probability in most SP scenarios. Simple shelters also exhibit relatively high availability probabilities, although their distribution is more dispersed and multimodal, suggesting considerable heterogeneity in their perceived availability across individuals and choice contexts. In contrast, civil protection structures and shelter stop shows relatively low and concentrated availability probabilities. Their distributions modes are located between approximately 0.2 and 0.5. Both distributions display two peaks suggesting distinct patterns of perceived availability across respondents. The availability probabilities for continuing the trip are similarly concentrated at intermediate levels, with a bimodal distribution characterized by peaks around 0.3 and 0.5. This indicates that continuing the trip is not universally included in travelers’ consideration sets, despite its strong conditional preference when included, as shown in **Table 10**. The results highlight the effects of distinguishing probabilistic choice-set formation from preferences conditional on consideration. The high perceived availability of dual-use facilities is consistent with their prominence in the most probable choice sets, whereas the relatively limited availability of civil protection structures and shelter stops may constrain their overall selection probabilities.

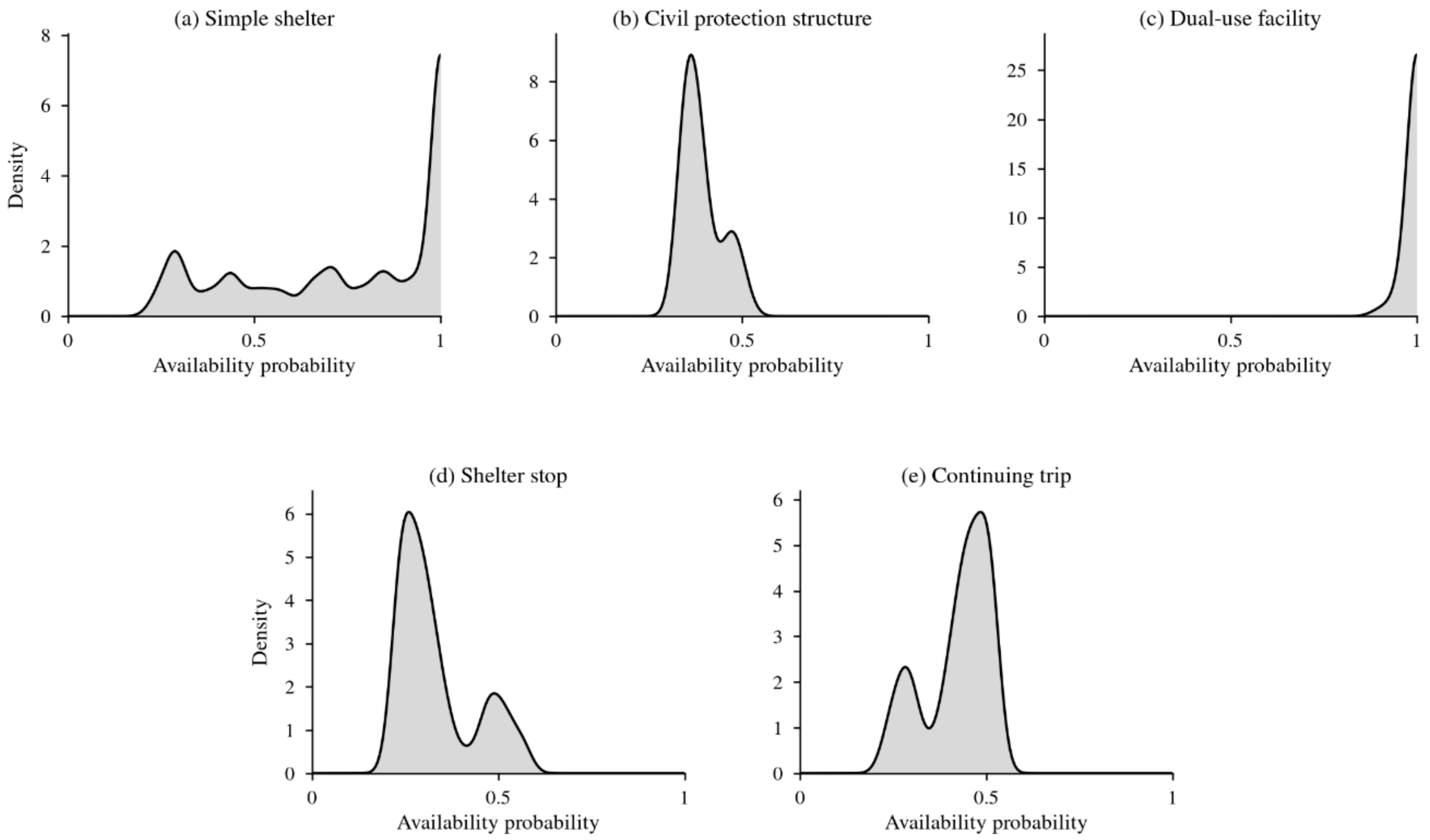

Figure 2. Distribution of alternative availability probability in the IAL-LV model

**Table 10** presents the predicted probabilities of all 31 nonempty choice sets and the corresponding conditional choice probabilities. The results demonstrate substantial heterogeneity in choice-set composition. The most probable choice set contains simple shelters and dual-use facilities, followed by the set containing simple shelters, dual-use facilities, and continuing the trip, and the set containing simple shelters, civil protection structures, and dual-use facilities. Together, these three choice sets account for 36.52% of the predicted choice-set distribution. The results also indicate that dual-use facilities are included in most of the highest-probability choice sets, consistent with their relatively high availability propensity in the choice-set generation model.

The conditional choice probabilities reveal a particularly strong preference for continuing the trip whenever this alternative enters the consideration set. Across the predicted choice sets containing continuing the trip, its conditional choice probability ranges from approximately 95% to 100%. For example, when all five alternatives are included, continuing the trip accounts for 95.2% of the conditional choice probability. This finding suggests that, conditional on being considered, trip continuation strongly dominates sheltering alternatives in the estimated choice component. Consequently, whether continuing the trip enters an individual’s perceived choice set is an important determinant of the probability of seeking shelter.

The results illustrate the interpretability of the IAL-LV framework in separating choice-set formation from conditional preference. Dual-use facilities appear in many of the most probable choice sets and account for a substantial share of predicted shelter choices, but this does not imply that they always provide the highest utility whenever considered. Likewise, continuing the trip has a strong conditional preference when included, even though it is absent from many of the predicted choice sets. Distinguishing these two behavioral mechanisms provides a clearer explanation of observed sheltering decisions than treating all five alternatives as universally available. From a policy perspective, the findings suggest that increasing the attractiveness of shelters may be insufficient to promote protective action unless travelers recognize continuing their current trips is not an feasible option.

Table 10. Predicted choice sets probability and conditional choice probability

| # | Choice set | Size | Choice-set probability | Cumulative choice-set probability | Choice probability within the choice set (%) | | | | |
|---|---|---|---|---|---|---|---|---|---|
| | | | | | **Simple shelter** | **Civil protection structure** | **Dual-use facility** | **Shelter stop** | **Continuing trip** |
| 1 | {Simple, Dual} | 2 | 15.37% | 15.37% | 30.7 | - | 69.3 | - | - |
| 2 | {Simple, Dual, Trip} | 3 | 10.58% | 25.95% | 0.6 | - | 0.5 | - | 98.9 |
| 3 | {Simple, Civil, Dual} | 3 | 10.57% | 36.52% | 18.4 | 43.2 | 38.4 | - | - |
| 4 | {Simple, Dual, Stop} | 3 | 9.24% | 45.76% | 18.4 | - | 38.4 | 43.2 | - |
| 5 | {Dual, Trip} | 2 | 7.34% | 53.10% | - | - | 0.5 | - | 99.5 |
| 6 | {Dual} | 1 | 7.31% | 60.41% | - | - | 100.0 | - | - |
| 7 | {Simple, Civil, Dual, Stop} | 4 | 7.00% | 67.41% | 13.1 | 27.8 | 25.5 | 33.7 | - |
| 8 | {Simple, Civil, Dual, Trip} | 4 | 6.81% | 74.22% | 0.6 | 0.4 | 0.5 | - | 98.5 |
| 9 | {Simple, Dual, Stop, Trip} | 4 | 5.45% | 79.67% | 0.6 | - | 0.5 | 3.3 | 95.6 |
| 10 | {Civil, Dual} | 2 | 3.91% | 83.58% | - | 52.8 | 47.2 | - | - |
| 11 | {Civil, Dual, Trip} | 3 | 3.88% | 87.46% | - | 0.4 | 0.5 | - | 99.1 |
| 12 | {Simple, Civil, Dual, Stop, Trip} | 5 | 3.80% | 91.26% | 0.6 | 0.4 | 0.5 | 3.3 | 95.2 |
| 13 | {Dual, Stop} | 2 | 2.45% | 93.71% | - | - | 50.0 | 50.0 | - |
| 14 | {Dual, Stop, Trip} | 3 | 2.39% | 96.11% | - | - | 0.5 | 3.4 | 96.1 |
| 15 | {Civil, Dual, Stop} | 3 | 1.34% | 97.44% | - | 32.7 | 30.6 | 36.7 | - |
| 16 | {Civil, Dual, Stop, Trip} | 4 | 1.28% | 98.73% | - | 0.4 | 0.5 | 3.4 | 95.7 |
| 17 | {Simple, Stop} | 2 | 0.25% | 98.97% | 33.4 | - | - | 66.6 | - |
| 18 | {Simple, Civil, Stop} | 3 | 0.24% | 99.21% | 17.6 | 40.5 | - | 41.9 | - |
| 19 | {Simple} | 1 | 0.22% | 99.44% | 100.0 | - | - | - | - |
| 20 | {Simple, Civil} | 2 | 0.21% | 99.64% | 28.1 | 71.9 | - | - | - |
| 21 | {Simple, Trip} | 2 | 0.088% | 99.73% | 0.6 | - | - | - | 99.4 |
| 22 | {Simple, Stop, Trip} | 3 | 0.087% | 99.82% | 0.6 | - | - | 3.3 | 96.1 |
| 23 | {Simple, Civil, Stop, Trip} | 4 | 0.081% | 99.90% | 0.6 | 0.4 | - | 3.3 | 95.7 |
| 24 | {Simple, Civil, Trip} | 3 | 0.077% | 99.98% | 0.6 | 0.4 | - | - | 99.0 |
| 25 | {Trip} | 1 | 0.0067% | 99.98% | - | - | - | - | 100.0 |
| 26 | {Civil} | 1 | 0.0043% | 99.99% | - | 100.0 | - | - | - |
| 27 | {Civil, Trip} | 2 | 0.0038% | 99.99% | - | 0.4 | - | - | 99.6 |
| 28 | {Stop} | 1 | 0.0029% | 99.99% | - | - | - | 100.0 | - |
| 29 | {Stop, Trip} | 2 | 0.0025% | 100.0% | - | - | - | 3.4 | 96.6 |
| 30 | {Civil, Stop} | 2 | 0.0017% | 100.0% | - | 51.9 | - | 48.1 | - |
| 31 | {Civil, Stop, Trip} | 3 | 0.0014% | 100.0% | - | 0.4 | - | 3.4 | 96.2 |

# 6. Discussion and policy implications

Transport-resilience research has traditionally emphasized the capacity of transport systems to absorb disruption, adapt operationally, and recover service (Mattsson and Jenelius 2015; Gonçalves and Ribeiro 2020; Gu et al. 2020). Under conditions of sustained threat, the relevant system property is continuity with interruptibility: the ability to preserve essential mobility while ensuring that travelers can interrupt an ongoing trip and access protection when threat conditions require it. The Kharkiv results provide empirical support for this reframing. Daily mobility continues under repeated alerts consistent with wider evidence that armed conflict reorganizes mobility and goes beyond suppressing it suppressing it (Waller et al. 2023; Shu et al. 2024; Havlin 2026). A transport system that preserves throughput without a corresponding capacity for safe interruption therefore provides only partial resilience under sustained threat. The modeling results show near-deterministic selection of continuing the trip whenever it is included in the choice set. This clearly show a strong separation between the perceived availability of continuing travel and the evaluation of shelter alternatives. Therefore, the policy objective is to ensure that continued movement is not the only feasible option when travelers would prefer or need to seek protection.

## 6.1 Trip interruptibility

The strong preference for continuing the trip when it remains in the perceived choice set highlights the importance of trip interruption as a policy priority. The results show that improving shelter accessibility and quality alone may be insufficient to encourage shelter-seeking behavior if travelers continue to perceive completing their current trips as a feasible option. Therefore, an important policy priority is to establish mechanisms that discourage or temporarily restrict trip continuation when threat conditions warrant immediate protection. For travelers already on-board transit or at transit stop, continuing their current trips can be guided by transit operators. The most directly supported policy is that transit agencies should distinguish operational feasibility from passenger preference during alerts. Passengers on board may have limited control over whether a vehicle proceeds, stops, or diverts, meaning that the observed continuation option can depend partly on operator decisions. Transit agencies should therefore establish clear operating procedures that distinguish circumstances in which service may continue from those requiring protective interruption. These procedures may include stopping at appropriate locations, redirecting services toward accessible protective facilities, and facilitating safe alighting when warranted. For travelers waiting at transit stops, the estimated negative main effect of this travel mode on the availability of continuing the trip suggests that their consideration of trip continuation differs from that of drivers. The significant random-effect interactions further indicate heterogeneous responses across transit contexts. This supports the development of mode-specific procedures rather than a uniform interruption rule for all travelers.

## 6.2 Traveler information and warning system

For traveler warning information system, the key element is actionable translating the warning message into the need to stop traveling. Previous protective-action research has consistently shown that warnings translate into behavior only when recipients identify a feasible and credible protective option (Sorensen et al. 2004; McBride et al. 2020), and impact-based warning research sharpens this by showing that messages describing what to do support clearer risk understanding than messages describing only what is happening (Potter et al. 2018).

The result from this study supports threat-specific guidance in place of a single generic instruction for all threat types. Warning message should clearly deliver information about threat types, remaining time budget until impact, potential time in shelters, which protective actions are feasible and access time to nearest shelter. Respondents in this study evaluate whether a shelter exists together with its form, expected duration, and protective adequacy. Guidance should also be coordinated with transit operating procedures so that passengers receive advice limited to actions that the service can support. In Ukraine’s context, the infrastructure for this already partly exists: the national ‘*Povitryana Tryvoha*’ air-alert app ecosystem and its newer granular “increased danger” tier can anchor a more actionable layer.

### 6.3 Shelter type matters

The results demonstrate that shelter type matters not only through preferences but also through differences in perceived availability. Dual-use facilities appear prominently in the most consideration sets and account for the largest observed shelter-choice share in the SP experiment. The choice-set model also identifies a positive and statistically significant relationship between the AS latent variable and the availability propensity of dual-use facilities. These findings suggest that dual-use facilities may provide an important component of in-motion protection strategies, particularly when they are recognized as accessible and credible protective options.

The estimated utility effects also show that dual-use facilities should not be treated as a homogeneous category. Both the large, high-quality and small-capacity profiles exhibit significantly lower utility than the corresponding reference dual-use configuration, with a larger negative coefficient for the small-capacity profile. Although these estimates cannot isolate the marginal effect of capacity from other profile characteristics, they provide evidence that different facility configurations may have different levels of attractiveness. Planning should therefore evaluate a range of dual-use facility types rather than assuming that either large, high-quality buildings or small neighborhood facilities are necessarily preferred in all circumstances. A practical strategy is to identify and assess existing public buildings, transport facilities, and other frequently visited locations that could provide credible protection during alerts. Such assessments should consider their protective suitability, access time, capacity, physical accessibility, and proximity to major travel flows. The negative AS effects for simple shelters and shelter stops also suggest that improving the perceived adequacy of these facilities may be important for encouraging their consideration. Clear identification, reliable information on protective functions, and accessible routes are essential for translating shelter provision into practical protective opportunities. Together, these measures would support a more diversified shelter network that accommodates different travel contexts and protective needs.

### 6.4 Protective accessibility under time pressure

Access pressure, defined as the ratio of the time required to reach a shelter to the estimated time remaining until impact, has a negative and statistically significant effect in both models. This consistent finding indicates that travelers evaluate shelter access relative to the urgency of the threat and judge travel time against the remaining time budget. As the access journey to shelter consumes a larger share of the remaining warning window, the shelter becomes less attractive. The results from this study provide empirical support for emerging approaches that treat protective accessibility as a time-sensitive component of urban mobility. The closest precursor is the Passafeguard framework, which links transit stops to time-verified shelter reachability and identifies high-mobility, low-protection locations through GIS-based isochrone analysis (Galkin et al. 2025). Similarly, the 15-minute protection concept adapts the logic of the 15-minute city to life-safety planning by assessing whether protective facilities can be reached within a defined time threshold and by monitoring spatial disparities through the Protective Accessibility Progression Classification (Galkin 2025). Both approaches shift attention from the nominal presence of shelters to their effective accessibility from locations where people are actually traveling. The present findings extend this line of work by showing that absolute proximity alone is insufficient. The behavioral relevance of a shelter depends on whether it can be reached within the threat-specific time budget. Protective accessibility should therefore be understood as a relative and context-dependent measure that combines network-based access time with the available warning window.

The planning implication is that shelter provision should be evaluated in terms of time-feasible access from the locations where travelers receive alerts. Assessments should incorporate time-to-shelter from transit stops, transfer points, major pedestrian routes, and road corridors, extending beyond administrative coverage or straight-line distance. Although the model leaves a universal maximum access-time threshold unidentified, it supports prioritizing interventions that reduce the proportion of the warning window required to reach protection. Feasible measures may include early warning to increase time budget, clearer directional guidance to shelters, removal of physical access barriers, and closer alignment between shelter locations and high-volume mobility hubs.

## 7. Conclusion

The results demonstrate that shelter type matters not only through preferences conditional on consideration but also through differences in perceived availability. Dual-use facilities feature prominently in the most probable choice sets and account for the largest observed shelter-choice share in the SP experiment. The choice-set model also identifies a positive and statistically significant relationship between the AS latent variable and the availability propensity of dual-use facilities. These findings suggest that dual-use facilities may provide an important component of in-motion protection strategies, particularly when they are recognized as accessible and credible protective options.

However, the conditional choice probabilities do not establish a universal preference hierarchy in which dual-use facilities dominate all other shelters. Their attractiveness depends on the alternatives considered alongside them. For example, civil protection structures and shelter stops can receive higher conditional choice probabilities than dual-use facilities in specific choice sets. This indicates that the relative attractiveness of shelter types is context-dependent and reinforces the need to distinguish choice-set formation from conditional preferences.

The estimated utility effects also show that dual-use facilities should not be treated as a homogeneous category. Both the large, high-quality and small-capacity profiles exhibit significantly lower utility than the corresponding reference dual-use configuration, with a larger negative coefficient for the small-capacity profile. Although these estimates cannot isolate the marginal effect of capacity from other profile characteristics, they provide evidence that different facility configurations may have different levels of attractiveness. Planning should therefore evaluate a range of dual-use facility types rather than assuming that either large, high-quality buildings or small neighborhood facilities are necessarily preferred in all circumstances.

A practical strategy is to identify and assess existing public buildings, transport facilities, and other frequently visited locations that could provide credible protection during alerts. Such assessments should consider their protective suitability, access time, capacity, physical accessibility, and proximity to major travel flows. The negative AS effects for simple shelters and shelter stops also suggest that improving the perceived adequacy of these facilities may be important for encouraging their consideration. Clear identification, reliable information on protective functions, and accessible routes are essential for translating shelter provision into practical protective opportunities. Together, these measures would support a more diversified shelter network that accommodates different travel contexts and protective needs.

**Acknowledgements** The authors used OpenAI’s ChatGPT (GPT-5.6) to assist with language editing, improving clarity and conciseness of the manuscript. All AI-assisted text was reviewed, revised, and verified by the authors, who take full responsibility for the final content of the manuscript.

**Author contributions** The authors confirm their contributions to the paper as follows: study conception and design: A. Galkin, K. Wang, and M. Ben-Akiva; survey design and data collection: A. Galkin; methodology development: K. Wang, M. Ben-Akiva, A. Galkin; data analysis and model estimation: K. Wang, M. Ben-Akiva and A. Galkin; interpretation of results: K. Wang, A. Galkin, and M. Ben-Akiva; manuscript preparation: K. Wang and A. Galkin; critical review and revision: K. Wang, M. Ben-Akiva, A. Galkin. All authors reviewed the results and approved the final version of the manuscript.

**Declaration of conflicting interests** The authors declared no potential conflicts of interest with respect to the research, authorship, and/or publication of this article.

**Funding** The authors disclosed no financial support for the research, authorship, and/or publication of this article.

# References

Aptech Systems. (2026). *GAUSS* [Computer software]. Chandler, AZ: Aptech Systems, Inc.

Bailey, J. H., & Deshazo, R. D. (2008). Providing healthcare to evacuees in the wake of a natural disaster: opportunities to improve disaster planning. The American journal of the medical sciences, 336(2), 124-127.

Borowska-Stefańska, M., Komornicki, T., Kowalski, M., Plesiński, C., & Wiśniewski, S. (2025). Changes in car-bus mobility in the context of the pandemic and the war in Ukraine in Rzeszów, Poland (2018–2024). Case Studies on Transport Policy, 101644.

Ben-Akiva, M., Bolduc, D., & Bradley, M. (1993). Estimation of Travel Choice Models with Randomly Distributed Values of Time. *RePEc: Research Papers in Economics*, *1413*, 88–97. https://ideas.repec.org/p/fth/lavaen/9303.html

Ben-Akiva, M., & Boccara, B. (1995). Discrete choice models with latent choice sets. *International Journal of Research in Marketing, 12*(1), 9–24. https://doi.org/10.1016/0167-8116(95)00002-J

Ben-Akiva, M., Walker, J., Bernardino, A. T., Gopinath, D. A., Morikawa, T., & Polydoropoulou, A. (2002). Integration of choice and latent variable models. In *Elsevier eBooks* (pp. 431–470). https://doi.org/10.1016/b978-008044044-6/50022-x

Bhat, C. R., & Dubey, S. K. (2014). A new estimation approach to integrate latent psychological constructs in choice modeling. *Transportation Research Part B Methodological*, *67*, 68–85. https://doi.org/10.1016/j.trb.2014.04.011

Dadashzadeh, N., Volkova, N., Ekmekci, M., Horpenko, D., Woods, L., & Nikitas, A. (2025). What psychological and socio-demographic factors can influence people’s intention to use ridesharing during the war? A case study in Ukraine. Transportation Research Part F: Traffic Psychology and Behaviour, 109, 211-230.

Galkin, A., Samchuk, G., Lyfenko, S., Botsman, A., Braterska, N., Hriekova, O., Drobotova, Y., & Tolmachov, I. (2025). Planning passafeguard in conflict zones and assessment of public transport stop accessibility to shelters. *Transportation Research Part A: Policy and Practice, 201*, 104669. https://doi.org/10.1016/j.tra.2025.104669

Galkin, A. (2025). 15-minute protection as an applied 15-minute city indicator: A data-driven metric and scenario engine for protective accessibility in Kharkiv. Journal of Urban Mobility, 8, 100166. https://doi.org/10.1016/j.urbmob.2025.100166

Galkin, A. (2026). Armed-conflict accessibility and equity in Kharkiv's public transport system. Journal of Transport Geography, 137, 104851. https://doi.org/10.1016/j.jtrangeo.2026.104851

Gonçalves, L. A. P. J., & Ribeiro, P. J. G. (2020). Resilience of urban transportation systems: Concept, characteristics, and methods. *Journal of Transport Geography, 85*, 102727. https://doi.org/10.1016/j.jtrangeo.2020.102727

Gu, Y., Fu, X., Liu, Z., Xu, X., & Chen, A. (2020). Performance of transportation network under perturbations: Reliability, vulnerability, and resilience. Transportation Research Part E: Logistics and Transportation Review, 133, 101809. https://doi.org/10.1016/j.tre.2019.11.003

Havlin, T. (2026). War-induced (im) mobilities and immobilizing effects in the context of the Russo-Ukrainian war. Mobilities, 21(1), 101-116.

Jin, J. G., Shen, Y., Hu, H., Fan, Y., & Yu, M. (2021). Optimizing underground shelter location and mass pedestrian evacuation in urban community areas: A case study of Shanghai. Transportation research part A: policy and practice, 149, 124-138.

Khalili, S., Mojtahedi, M., Steinmetz, C., & Sanderson, D. (2024). A Systematic Literature Review on Transit-Based Evacuation Planning in Emergency Logistics Management: Optimisation and Modelling Approaches. Buildings, 14(1), 176. https://doi.org/10.3390/buildings14010176

Li, A. C., Nozick, L., Xu, N., & Davidson, R. (2012). Shelter location and transportation planning under hurricane conditions. Transportation Research Part E: Logistics and Transportation Review, 48(4), 715-729.

Lucas, K. (2012). Transport and social exclusion: Where are we now? *Transport Policy, 20*, 105–113. https://doi.org/10.1016/j.tranpol.2012.01.013

Lucas, K. (2019). A new evolution for transport-related social exclusion research? *Journal of Transport Geography, 81*, 102529. https://doi.org/10.1016/j.jtrangeo.2019.102529

Manski, C. F. (1977). The structure of random utility models. *Theory and Decision, 8*(3), 229–254. https://doi.org/10.1007/BF00133443

Mattsson, L.-G., & Jenelius, E. (2015). Vulnerability and resilience of transport systems—A discussion of recent research. *Transportation Research Part A: Policy and Practice, 81*, 16–34. https://doi.org/10.1016/j.tra.2015.06.002

McBride, S. K., Bostrom, A., Sutton, J., de Groot, R. M., Baltay, A. S., Terbush, B., Bodin, P., Dixon, M., Holland, E., Arba, R., Laustsen, P., Liu, S., & Vinci, M. (2020). Developing post-alert messaging for ShakeAlert, the earthquake early warning system for the West Coast of the United States of America. *International Journal of Disaster Risk Reduction, 50*, 101713. https://doi.org/10.1016/j.ijdrr.2020.101713

Potter, S. H., Kreft, P. V., Milojev, P., Noble, C., Montz, B., Dhellemmes, A., Woods, R. J., & Gauden-Ing, S. (2018). The influence of impact-based severe weather warnings on risk perceptions and intended protective actions., *International Journal of Disaster Risk Reduction*, 30, 34–43.

Olkhova, M., Natapov, A., Plyhun, O., Larimian, T., & Roslavtsev, D. (2025). Could the war disruption in Ukraine move micromobility forward? Stakeholders’ perspective. *European Transport Research Review, 17*, Article 45. https://doi.org/10.1186/s12544-025-00742-9

Radio Svoboda. (2022). *Шмигаль закликав до переходу на «економіку воєнного стану» і розповів про кроки уряду* [Shmyhal called for a transition to a “wartime economy” and described the government’s actions]. https://www.radiosvoboda.org/a/news-shmyhal-ekonomika-voiennoho-stanu/31738781.html

Palhazi Cuervo, D., Kessels, R., Goos, P., & Sörensen, K. (2016). *An integrated algorithm for the optimal design of stated choice experiments with partial profiles*. Transportation Research Part B: Methodological, 93, 648–669. https://doi.org/10.1016/j.trb.2016.08.010

Rossolov, O., Potaman, N., Levchenko, O., & Susilo, Y. O. (2025). Urban mobility under armed conflict: Shifts in mode preferences and public transport fare behaviors. *European Transport Research Review, 17*, Article 17. https://doi.org/10.1186/s12544-025-00714-z

Raveau, S., Álvarez-Daziano, R., Yáñez, M. F., Bolduc, D., & De Dios Ortúzar, J. (2010). Sequential and simultaneous estimation of hybrid discrete choice models. *Transportation Research Record Journal of the Transportation Research Board*, *2156*(1), 131–139. https://doi.org/10.3141/2156-15

Rose, J. M., & Bliemer, M. C. J. (2009). *Constructing efficient stated choice experimental designs*. Transport Reviews, 29(5), 587–617. https://doi.org/10.1080/01441640902827623

State Statistics Service of Ukraine. (2021). *Resident population of Ukraine by sex and age as of January 1, 2021* [Data set]. https://ukrstat.gov.ua/druk/publicat/kat_u/2021/zb/06/zb_rpn21_ue.xlsx

Sorensen, J. H., Shumpert, B. L., & Vogt, B. M. (2004). Planning for protective action decision making: Evacuate or shelter-in-place. *Journal of Hazardous Materials, 109*(1–3), 1–11. https://doi.org/10.1016/j.jhazmat.2004.03.004

Shu, Y., Chen, X., & Di, X. (2024). Mobility Pattern Analysis during Russia–Ukraine War Using Twitter Location Data. Information, 15(2), 76.

Swait, J., & Ben-Akiva, M. (1987). Incorporating random constraints in discrete models of choice set generation. *Transportation Research Part B: Methodological, 21*(2), 91–102. https://doi.org/10.1016/0191-2615(87)90009-9

Waller, S. T., Qurashi, M., Sotnikova, A., Karva, L., & Chand, S. (2023). Analyzing and modeling network travel patterns during the Ukraine invasion using crowd-sourced pervasive traffic data. Transportation research record, 2677(10), 491-507.

Wei, Y., Jin, L., Xu, M., Pan, S., Xu, Y., & Zhang, Y. (2020). Instructions for planning emergency shelters and open spaces in China: Lessons from global experiences. *International Journal of Disaster Risk Reduction*, 51, 101813. https://doi.org/10.1016/j.ijdrr.2020.101813

Xu, J., Yin, X., Chen, D., An, J., & Nie, G. (2016). Multi-criteria location model of earthquake evacuation shelters to aid in urban planning. International Journal of Disaster Risk Reduction, 20, 51-62.

Yang, X., Ban, X. J., & Mitchell, J. (2018). Modeling multimodal transportation network emergency evacuation considering evacuees’ cooperative behavior. Transportation research part A: policy and practice, 114, 380-397.

Yu, S., Du, J., Cruz, A. M., Schmöcker, J. D., & Ma, W. (2026). Multi-class traffic mass evacuation optimization considering non-compliance behavior. Transportation Research Part A: Policy and Practice, 207, 104940